# An approach to use safety assessment results at vehicle level to determine the safety impact at traffic level

**Dr. ir. Olaf Op den Camp**
Senior Consultant Safety Assessment, TNO Integrated Vehicle Safety
Automotive Campus 30, 5708 JZ Helmond, the Netherlands
olaf.opdencamp@tno.nl

**Dr. ir. Kingsley Adjenughwure**
Specialist Traffic Safety, TNO Sustainable Urban Mobility & Safety
Anna van Buerenplein 1, 2595 DA Den Haag, the Netherlands
kingsley.adjenughwure@tno.nl

## ABSTRACT

Car manufacturers and AV-developers are currently developing different types of Automated Driving Systems (ADS) with different functionalities and levels of automation. Legislation and regulations are being drafted to support the safe deployment of such automated vehicles on public roads. Simultaneously, safety assessment methods are developed for certification and type approval of vehicles with ADS by vehicle authorities. Despite the advancement in this area, the current type approval process is focused on the safety performance of a vehicle or vehicle system. Upon the outcomes of such assessment, approval is given to deploy the vehicle (within regulatory constraints) on the public road. The implications on the safety at traffic level which is important for policy makers at ministerial level is not considered in these methods making it difficult for them to fully support the deployment of such vehicles on public roads.

To help policy makers objectively make decisions regarding large-scale deployment of automated vehicles on public roads, an approach to provide quantitative evidence on their safety and other related impact on traffic level is proposed in this paper. The described approach uses safety assessment results at vehicle level (e.g. resulting out of the type approval process) to determine the safety impact at traffic level, considering a potentially large market penetration of such newly developed automation technology. We describe the methodological steps of the proposed approach and discuss future pathways for joint collaboration between type approval authorities, safety experts and policy makers during the implementation of the approach.

# INTRODUCTION

Large efforts are being made by industry and authorities to accelerate the introduction of Automated Driving Systems (ADS) on public roads. Apart from the economic impact, automation technologies potentially have a large effect on efficient use of the public road and on traffic safety, especially when these technologies have gained a significant market share. Type approval authorities perform safety assessment procedures for certification and type approval of individual vehicle types to determine if the vehicle meets the legal requirements so that it can be approved for deployment on the public road. The safety assessment considers the scenarios and variations to the scenarios that can be reasonably expected in the current traffic situation, with the current presence of automated systems. Such safety assessment provides a detailed view on the safety at vehicle level: how does the vehicle under assessment respond to the current situations that can be expected on the road? Such methods often do not explicitly consider safety on traffic level at high penetration rates of the vehicles.

On the other hand, traffic simulations that are used by policy makers to determine the long-term impact of automated driving functions on traffic, e.g., for higher penetration rates of automated driving, do not consider the safety results that become available from safety assessment at vehicle-level. Moreover, the difference in assessment methods between vehicle- and traffic-level safety often makes it difficult for manufacturers to translate safety argumentation made on a vehicle level to safety argumentation in traffic required by policy makers for large scale deployment scenarios.

In this paper, we present a novel safety assessment methodology which combines both vehicle and traffic level assessment in one unified framework. The methodology is uniquely designed to merge safety simulation results from high-fidelity vehicle-level simulations as performed by vehicle manufacturers or AV-developers with results from low-fidelity traffic-level simulations as performed by traffic experts. The results are expected to support manufacturers in developing requirements and specifications of their automated driving systems. Policy makers will use such results to get an understanding of the safety impact of the large-scale introduction of automated driving on public roads and to develop effective policies and regulations and maximize the benefits of automated driving at scale.

The rest of the paper is organized as follows. First, we will present the results of a literature to reflect on the current state of the art of safety assessment methods. Some literature was dedicated to the assessment of safety at vehicle level, some on traffic level. After discussing the most important findings of the literature study, we will introduce the novel hybrid vehicle-traffic level safety assessment methodology to support large-scale deployment of automated driving on public roads. Finally, after a discussion of the new methodology, we will draw conclusions and provide an outlook of the next steps in this research.

# METHODOLOGY

After sharing the main conclusions from a literature study into the state of the art of safety assessment methods at vehicle and at traffic level, we will propose a hybrid methodology that combines a method for safety assessment at vehicle level with traffic level simulations to construct a model for predicting safety at traffic level that is capable of dealing with high penetration rates of automated driving vehicles.

## LITERATURE STUDY

Different type of state-of-the-art safety assessment frameworks that have been reported in recent years have been analyzed. Our literature review is thus not focused on analyzing the individual studies but rather on the clustering of those studies based on the assessment approach followed. Based on our extensive literature review, three types of framework are distinguished:

**Vehicle assessment methods** such as described in [1], [2], [3], [4], [5], [6] and [10] are defined to support the safety argumentation for individual vehicles or vehicle types. For vehicle-level safety assessments, a driving performance model (typically of a safe and competent driver) is used as a reference to compare the AD system to. In the listed studies, results are extrapolated and projected to estimate the impact for higher penetration rates, without the use of traffic simulations.

**Traffic-level assessment methods** focus on the effect of automated driving in traffic with higher penetration rates. The overall effect on traffic safety is targeted by these methods. These frameworks are designed for overall safety impact of automated driving. As examples of such approaches, Oikonomou et al. [7] propose a methodological framework for estimating crash rates of connected and automated vehicles (CAVs) using traffic microsimulation and surrogate safety measures, without detailed vehicle-level simulations. Papadouli et al. [16] also follow a similar approach but with focus on comparing traffic conflicts under different penetration rates of CAVs. In these approaches detailed vehicle level simulations are not used, hence their accuracy is limited.

**Methods Combining Vehicle and Traffic-level assessment methods**

The literature study shows that traffic level simulations are needed to come to reliable estimates of the safety impact of automated driving for higher penetration rates. However, such traffic simulations are not yet considering details that are available from vehicle-level assessments. It is expected that the reliability of impact estimations for higher levels of market share of automated driving can be improved by coupling both types of assessment and some recent studies have made an attempt to make such a coupling.

The Hi-Drive project [8] and Rösener [9] follow an approach in which traffic-level simulations are used to estimate the exposure of a specific automated driving vehicle to a given set of scenarios – for different penetration rates of automated driving systems in the total fleet. Subsequently, vehicle simulations are used to determine what scenarios (in combination with the AD-function of the vehicle under test) result in a collision or not. Although these studies make an attempt to couple vehicle and traffic level simulations, they have some important limitations. First, they assume that only the frequency of scenarios (exposure) will change and the scenario parameter distributions (Probability Density Functions of driving behavior parameters, PDF) are not affected by the share of ADS on the road. This is of course not true as high penetration of ADS can also lead to a change in driving behavior for other road users. Another limitation is that they rely only on vehicle simulations to estimate collision probability of a scenario. Due to resources and time requirements for those vehicle simulations, this approach is not scalable to a large number of scenarios. Finally there is no coupling between the human driver models used in the vehicle simulation (model of a competent human driver) with those used in the traffic simulation (average driver). This makes it difficult to combine results of simulations from both levels. Given these limitations, a proper coupling of vehicle simulations and traffic simulations is required.

In the next section, a proposal for such a coupling is described.

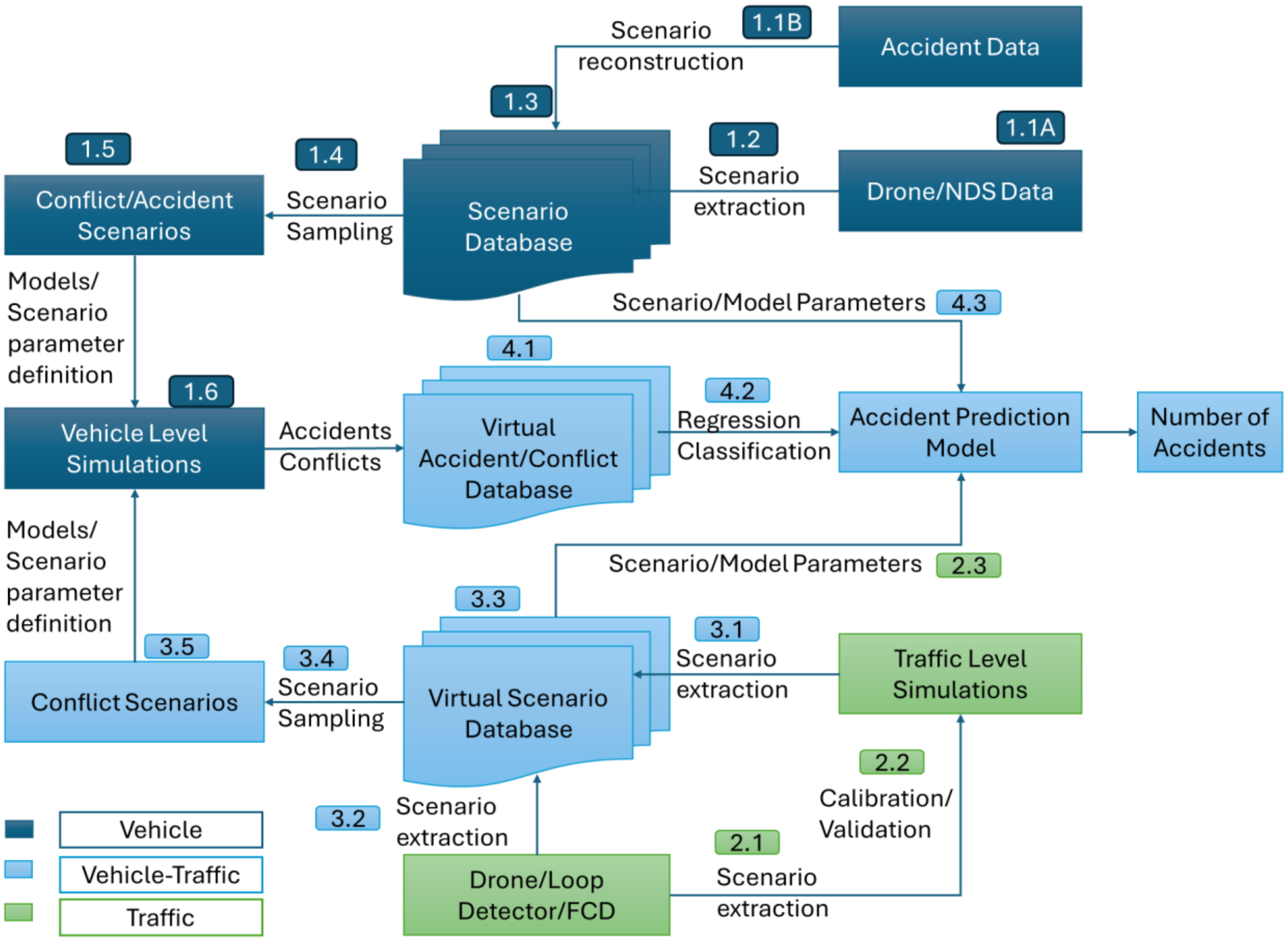

**Figure 1. Schematic view on the proposed vehicle-traffic safety assessment methodology**

# COUPLING VEHICLE AND TRAFFIC-LEVEL SIMULATIONS

In this paper, we propose a methodology of coupling vehicle- and traffic-level simulations that is an extension to the method proposed in [8] and [9]. In the described methodology, sampling is not only performed from scenario distributions that are available from real-world data collection, but also from traffic simulations with various penetration rates of ADS. Hence, there is no assumption of fixed scenario parameter distributions. Moreover, we will construct an accident prediction model to limit the number of additional vehicle simulations, as these are notoriously time-consuming. And thirdly, a harmonized human behavioral modelling approach will be used both on traffic and vehicle level by using the concepts of “the average driver” in the population and of a “careful and competent” driver [11].

The methodology works for traffic level assessment of ADS in a target operational domain (TOD, [12]). All data used in the assessment should be collected in the physical location of the TOD or from another TOD in a different location with very similar characteristics. The proposed methodology is divided into three levels namely: vehicle, traffic and vehicle-traffic. The proposed methodology is depicted in Figure 1. The colors in the graph refer to the different levels:

- Dark blue for the vehicle level, making use of established scenario-based vehicle-level safety assessment methods as established in SUNRISE [1], V4SAFETY [4], and StreetWise [10];
- Green for the traffic level, making use of data collection at traffic level and traffic level simulations similar to those in Hi-Drive [8] and Rösener [9];
- Light blue for the integrated vehicle-traffic level, with inputs from vehicle level simulations and traffic level simulations. These blocks represent new innovations we propose in the overall methodology.

The methodology distinguishes four steps:

## Step 1: Vehicle level simulations (current conflicts and accidents)

On the vehicle level, trajectory data is collected via various means such as naturalistic driving studies (NDS), real world testing, and drone data. In a separate activity, accident reconstruction is performed of accidents that occur in the TOD (e.g. on highways). The accident reconstruction is intended to determine the cause of the accident and the trajectories of the vehicles during the pre-crash phase to reconstruct the accident scenario. Often simulations and track tests are used to complement the accident investigation.

From this data, scenarios are extracted using a scenario mining technique (such as TNO StreetWise [13]) and stored in a scenario database. The scenario database covers all types of scenarios ranging from every day-driving scenarios to conflicts and critical scenarios. From the scenario database, a sampling technique is applied to select relevant scenarios for detailed vehicle level simulation. The sampling technique prioritizes the selection of scenarios that are classified as traffic conflicts. This selection process creates the link between scenario-based testing and traffic conflict analysis as done in [7] and [16].

For this simulation, a unified human driver model is used but with different parameters. The competent and careful driver model parameters for representing the ego vehicle and the model parameters of an average driver in the population to represent all other participants in the simulation. During the simulation, the driver model parameters together with the scenario parameters are initialized and the simulation is executed. The simulation outcome can be stored as either a discrete value (i.e. collision happening or not) or a continuous probability of collision, possibly with an indication of the severity of the outcome. After the simulation ends, the simulation parameters (independent variables) and the collision outcome (dependent variable) are stored in a simulated crash/collision database. In the database, simulated scenarios that led to collision are labelled as crashes while the rest are labelled as conflicts. This procedure is repeated for all relevant scenarios.

### Step 2: Traffic level calibration and validation of current traffic behavior

On the traffic level, trajectory data is collected via infrastructure cameras or drone data. The choice of the drone/video data for traffic level is that it can capture driving behavior of thousands of drivers in traffic at once. This data is combined with traffic level data such as average speeds and flows from loop detectors and floating car data (FCD) to calibrate and validate human driving behavior in traffic using a traffic simulation model. The human driver model used is the same as the one used in the vehicle level simulation but with parameters for the whole population of drivers (both average and competent).The traffic simulation model is validated in two steps. First on a traffic level by matching average speeds and flows at specific locations to those in simulation. After this, a vehicle level validation is performed by matching relevant scenario frequencies and parameter distributions from the drone data with those from the traffic simulation. This step produces a calibrated and validated traffic simulation model which can then be used to simulating different penetration rates of ADS in the future.

### Step 3: Vehicle and Traffic level simulations of current and future behavior

In this step, vehicle level simulations are executed both for current and future scenarios extracted from traffic level simulations at different penetration rate of ADS. We expect scenario parameter distributions (PDF) to change in the future with the introduction of ADS especially at medium to higher penetration rates. This is expected because human drivers will adapt their behavior when interacting with ADS (short-term adaptation) but they may also adapt their driving behavior even when interacting with other human drivers (long-term adaptation). Moreover, though ADS will be developed to show ‘safe and responsible’ human-like behavior, the variation in their behavior will differ from the variation in behavior of human drivers. To account for this behavioral adaptation and change, the calibrated traffic simulation model from Step 2 is run several times assuming different penetration rates of ADS including both current situation (0% penetration) and future situation (higher penetration rates of ADS).

After the traffic simulations, instead of storing only the information of scenario frequencies as is done in [9], scenarios are extracted and stored in a virtual scenario database using the same scenario extraction methods as described in Step 1. We use the term virtual scenarios to refer to scenarios extracted from a traffic simulation. From the virtual scenario database, a sampling technique is then applied to select relevant scenarios for detailed vehicle level simulation. After the simulation, model/scenario parameters (independent variables) and the simulation results (dependent variable) are added to the virtual accident/conflict database.

## Step 4: Accident Prediction/Classification Model ( Current and Future Scenarios)

In this step the model and scenario parameters (independent variables) and simulation collision outcome (dependent variables) from detailed vehicle level simulations of current and future conflicts in Step 3 are used to develop a traffic-accident prediction model (i.e. to predict the probability of accident or determine if a conflict scenario will lead to an accident or not). The advantage of the prediction model is that it enables accident predictions to be made for any extracted scenario (current or future) without the need to actually simulate the scenario on a vehicle level. The model is validated using data which are available from the vehicle level simulations of real and simulated scenarios. The validation compares the vehicle simulation outcome with the model predicted outcome. Once model is validated, it can be applied to estimate the number of accidents but at vehicle level and traffic level.

## Estimating Safety Impact on Traffic Level based on Vehicle Level Assessment

To estimate the number of accidents on traffic level, we extract conflict scenarios from traffic level data (real or simulated). These scenarios are then used as input directly to the accident prediction model (Step 4) without the need for additional detailed vehicle simulation. The accident predictions (i.e. assessment) from all extracted vehicle level conflict scenarios is then used to directly estimate number of accidents on traffic level.

In contrast to traffic conflict analysis techniques such as applied in [6] which uses only traffic level data and distribution of time to collision (TTC) to derive expected number of accidents, our approach uses both traffic level data and detailed vehicle level accident prediction about a scenario to derive number of accidents on traffic level. This ensures that traffic safety impacts are directly related to behavior on a vehicle level instead of just correlation.

# DISCUSSION, CONCLUSION AND OUTLOOK

In this paper, we have presented a method to integrate vehicle-level and traffic-level simulations, for estimating the impact of higher levels of automated driving penetration rates on the safety at traffic level. The current proposal is based on a literature review and an analysis of the TNO expertise into scenario-based assessment methodologies following the UNECE multi-pillar NATM approach [2]. One of the pillars in NATM refers to the use of virtual simulation. Simulation makes it possible to evaluate a large number of scenarios and its variations that are necessary for testing complex and integrated automated driving systems that can no longer be tested individually [14]. Also the expertise of TNO regarding the collection and use of traffic scenarios for the generation of test scenarios has been incorporated into this proposal [13].

Although care has been taken in developing the methodology and integrating vehicle and traffic level simulations, we acknowledge that there are some limitations of our proposed approach. One of the limitations is that it is difficult to validate the methodology on both levels and ensure consistency of results without explicit collaboration between experts and authorities on both levels. This collaboration task is not trivial as it requires agreement on models, simulation tools and assessment indicators on both vehicle and traffic level. To overcome this limitation ,we propose to organize a special workshop on the methodology where all relevant stakeholders are present. In the coming years, we intend to test the proposed approach in the Netherlands.

After discussing the proposed methodology with safety assessment experts, simulation engineers, traffic experts, type approval organizations, and policy makers in the Netherlands, it will be implemented as a proof of concept (PoC). The objective of the PoC-implementation is to validate the methodology on a relevant use case in the Netherlands. As a first application, the methodology will be validated on the introduction of Advanced Cruise Control (ACC) on the Dutch roads. We will use the methodology to show the impact of the introduction of ACC over the last decade up to the current penetration rate. Once validated, we will demonstrate how to estimate the impact for much higher penetration rates of ACC, which is to be expected in the coming years.

As a next step, we will show how to use the methodology for the introduction of higher levels of automation such as Automated Lane Keeping Systems (SAE level 3) following UNECE regulation R157 [15].

We believe the method, once validated, will be very valuable for vehicle authorities and policy makers to get access to the impact of new automation features being introduced on public roads, not only at low penetration rates, but also at higher penetration rates with high probability that automation systems will not only respond to human driving behavior, but also automated driving behavior.